# A Training-Free LLM-based Agentic System for Natural-Language-Guided Customized Power Grid Model Generation

Zhenghao Zhou, *Student Member*, *IEEE*, Yiyan Li, *Member*, *IEEE*, Yike Guo, Xinyi Ma, Xiaoyuan Xu, *Senior Member*, *IEEE*, Zheng Yan, *Senior Member*, *IEEE*, and Mo-Yuen Chow, *Life Fellow*, *IEEE*

***Abstract*—Power system studies often require grid models with prescribed network properties and operating conditions. This paper presents a training-free agentic system that combines a Large Language Model (LLM) with engineering tools for customized power grid model generation and revision. The LLM agent interprets natural-language requests to establish structured engineering requirements, which guide task planning and tool selection for model construction and evaluation. Throughout execution, the agent uses validation feedback to revise the plan or network within the permitted scope and retrieves verified experience to support recovery from planning failures. The case studies demonstrate that the system meets study-specific requirements in distribution and transmission networks while maintaining electrical feasibility. The agentic system generates diverse models that satisfy the same requirements and controls model properties in response to changes in user requirements. Across the four evaluated backbone LLMs, the system maintains consistent final model acceptance rates. The implementation is available at https://github.com/ZachariahZhou/GridGen-Agents.**

## I. INTRODUCTION

SYNTHETIC power grid models are fundamental tools for evaluating power system methods. Standardized benchmark cases have been widely used in power system studies, such as the IEEE 33-bus distribution system and the IEEE 118-bus transmission system. These benchmark models are designed for common evaluation settings and provide limited support for study-specific requirements. Adapting existing cases to a particular study requires coordinated modifications of the network model and its parameters. Such modifications involve multiple aspects of the model and require careful engineering verification. Thus, customized generation methods are needed to construct power system models according to study specifications and provide cases suitable for subsequent analysis [1], [2].

Existing approaches to synthetic grid generation can be broadly classified as rule-based, data-driven, and Large Language Model (LLM)-based methods. Rule-based methods use engineering procedures to construct network topologies and assign electrical parameters. For transmission grids, these procedures draw on statistical properties of existing networks [3], [4], [5]. For distribution feeders, they use network data and equipment models to determine feeder structure and component ratings [6], [7]. Structural and operational criteria provide a basis for evaluating the resulting models [8]. CP-SyNet [9] generates distribution feeders from user-specified configurations and adjusts electrical parameters when power flow analysis identifies operating limit violations. AutoSynGrid [10] generates transmission grids for a specified network size and loading level and evaluates the agreement between their statistical properties and those of actual grids. In both workflows, researchers select the generator settings that represent the intended study conditions.

Data-driven methods learn network characteristics from existing systems and reference datasets. Soltan et al. propose a learning-based framework that generates synthetic power grids based on statistical properties of reference networks [11]. Graph neural network-based approaches model relationships between network components and learn structural patterns in power networks [12], [13]. Furthermore, deep generative models learn distributions from power system data to generate samples with specified characteristics [14]. For model generation, FeederGAN [15] applies graph adversarial learning for feeder generation, while UG-GAN [16] extends this approach to unbalanced distribution systems by incorporating three-phase connectivity, component attributes, and network correction. More recent methods also account for operating conditions. He et al. [17] jointly generate network structures and time-varying loads, while Xiao et al. [18] incorporate power flow feasibility and operating limits into diffusion-based scenario generation. These methods can reproduce characteristics of the reference systems across a population of synthetic grids. For a particular study, the requested properties must also guide the sampling or selection of individual cases.

LLMs can interpret natural-language instructions and use them to guide computational workflows. In power systems,

This work was supported by National Natural Science Foundation of China under Grant 52307121 and Grant U24B6009. (Corresponding author: Yiyan Li.)

Zhenghao Zhou, Yiyan Li, Yike Guo and Xinyi Ma are with the College of Smart Energy, Shanghai Non-Carbon Energy Conversion and Utilization Institute, and Key Laboratory of Control of Power Transmission and Conversion, Ministry of Education, Shanghai Jiao Tong University, Shanghai, 200240, China. (e-mail: zhenghao.zhou@sjtu.edu.cn, yiyan.li@sjtu.edu.cn, yike.guo@sjtu.edu.cn, xinyi_ma@sjtu.edu.cn).

Xiaoyuan Xu and Zheng Yan are with the Key Laboratory of Control of Power Transmission and Conversion, Ministry of Education, and the Shanghai Non-Carbon Energy Conversion and Utilization Institute, Shanghai Jiao Tong University, Shanghai 200240, China. (e-mail: xuxiaoyuan@sjtu.edu.cn, yanz@sjtu.edu.cn).

Mo-Yuen Chow is with the Global College, Shanghai Jiao Tong University, Shanghai, 200240, China. (e-mail: moyuen.chow@sjtu.edu.cn).

such instructions have been used to specify operating conditions for optimal power flow [19] and to guide time-series analysis [20]. For grid model generation, users can specify network characteristics and operating conditions in natural language.

LLM-based methods for grid generation can be classified as training-free or training-based according to whether the pretrained model parameters are updated for the task. Training-free methods use prompting or external engineering tools to guide model construction. Song et al. [21] use an LLM to assist in generating power network graphs. Ni et al. [22] construct the topology using engineering rules and use an LLM to initialize electrical parameters, which are adjusted using power flow feedback. Deng et al. [23] use external tools to generate and refine grid models according to user instructions. These methods avoid task-specific model training and provide a natural-language interface for customized grid modeling. However, models generated directly by an LLM or with limited support from engineering tools may still fail to meet the specified modeling requirements. For example, some OpenDSS models generated by GPT-4 required correction before power flow analysis, even for small distribution networks [24]. As size increases, formatting errors become more frequent and prevent the solver from reading the model [25]. Even a well-formulated model may violate power system operating constraints [26]. Training-based approaches incorporate domain knowledge and physical constraints through supervised fine-tuning followed by reinforcement learning to improve the structural consistency and electrical feasibility of generated grid models [25], [27]. The limitation of these approaches is the requirement for datasets containing detailed grid models, which are difficult to obtain for power system applications.

Rule-based and data-driven approaches typically require users to express study requirements through predefined parameters or conditioning variables. LLM-based methods can interpret natural-language requests and use engineering tools to construct grid models. In power system studies, modeling requests range from detailed network specifications to open-ended descriptions of the intended study. However, existing methods offer limited flexibility in selecting construction and verification procedures to suit each request and in revising the modeling plan in response to engineering feedback.

To address this challenge, we present GridGen-Agent, an open-source, training-free agentic system for generating and revising power grid models from natural-language requests. The LLM interprets each request by distinguishing explicit requirements from inferred design choices. This interpretation guides task planning and tool selection for network construction and power flow analysis. The agent uses diagnostic feedback to revise the plan and network, drawing on verified corrections stored in memory when planning fails. Exported models can be reloaded and evaluated to verify their contents and electrical performance. The main contributions of this work are summarized as follows.

1. We propose and open-source a training-free LLM-based agentic system for customized power grid model generation. The agent interprets user requirements to plan modeling tasks and coordinate engineering tools for construction and verification. The system supports distribution and transmission networks within a unified workflow that checks the delivered models against the requested properties and electrical operating limits.

2. We extend grid customization from network attributes to research objectives and measurable electrical responses. The system translates research objectives into study configurations that preserve the required common conditions across comparison cases. It also supports network adjustments to meet prescribed response intervals under defined perturbations, enabling the generated models to exhibit the electrical characteristics required by the intended study.

3. We develop a feedback-guided workflow for adapting modeling plans and revising existing grid models. The agent uses engineering diagnostics to select corrections within the permitted scope while preserving protected model properties. Verified experience from previous tasks supports recovery from planning failures and informs subsequent modeling decisions.

The rest of this paper is organized as follows: Section II introduces the methodology. Section III presents the case studies. Section IV concludes the paper.

## II. METHODOLOGY

### *A. Problem Formulation*

Given a natural-language request $q$, the task is to construct a power grid model $G$ that satisfies the specified requirements and admits a power flow solution within the applicable operating limits. For revision, the model $G_p$ is modified while preserving designated properties. The grid model is represented as

$$G = (V, E, \Theta, I, C), E_{\text{on}} = \{e \in E : s_e = 1\}, \tag{1}$$

where $V$ and $E$ denote the bus and physical branch sets, respectively, while $\Theta$, $I$ and $C$ represent the electrical parameters, injections and controls. The branch status $s_e$ defines the energized set $E_{\text{on}}$, which excludes normally open ties for connectivity and radiality checks. Distribution models retain component-level phase connections, whereas transmission models use a balanced positive-sequence representation. The user request q is recorded in the structured requirement specification $K$,

$$K = \text{Compile}(q) = (H, P, D, A, S), \tag{2}$$

where $H$ contains the required model conditions, $P$ specifies the protected properties and $D$ defines the deliverables. The admissible actions and their bounds form $A$, while the source records $S$ distinguish explicit user requirements from inferred design choices. Inferred choices remain adjustable under the explicit requirements. The hard requirements and electrical constraints define the feasible set of grid models as

$$\begin{aligned} F_K = \{G : h_i(G) = 1, \quad \forall i \in I_H, \\ \delta_{\text{PF}}(G) = 1, \quad g_j(G) \leq 0, \quad \forall j\}, \end{aligned} \tag{3}$$

where $I_H$ indexes the hard requirements and $h_i(G) = 1$ indicates satisfaction of requirement $i$, including any response interval evaluated under the prescribed perturbation. The conditions $\delta_{\mathrm{PF}}(G)=1$ and $g_j(G) \leq 0$ require power flow convergence and compliance with operating limit $j$, respectively. For revision, the model must be obtainable from $G_p$ through actions in $A$ while preserving the properties in $P$.

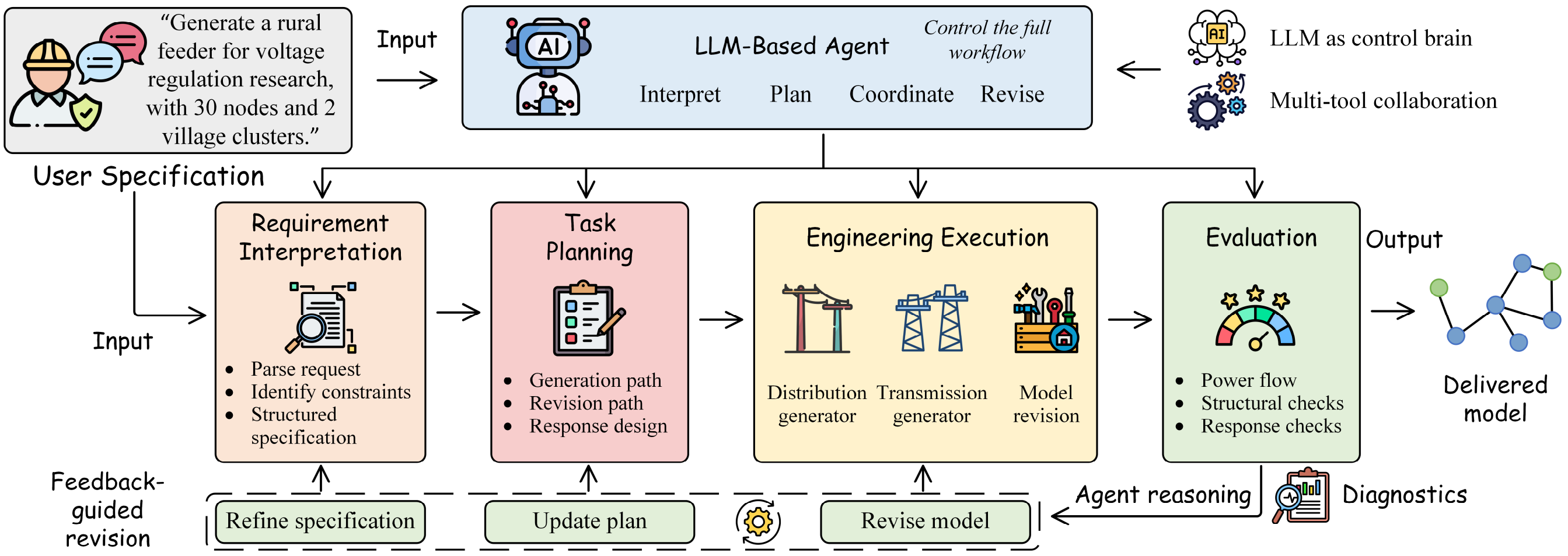

Fig. 1. GridGen-Agent workflow for customized grid generation and revision. The LLM coordinates four stages under the recorded requirements. The agent uses diagnostic feedback to select corrections at the interpretation, planning or network revision stage.

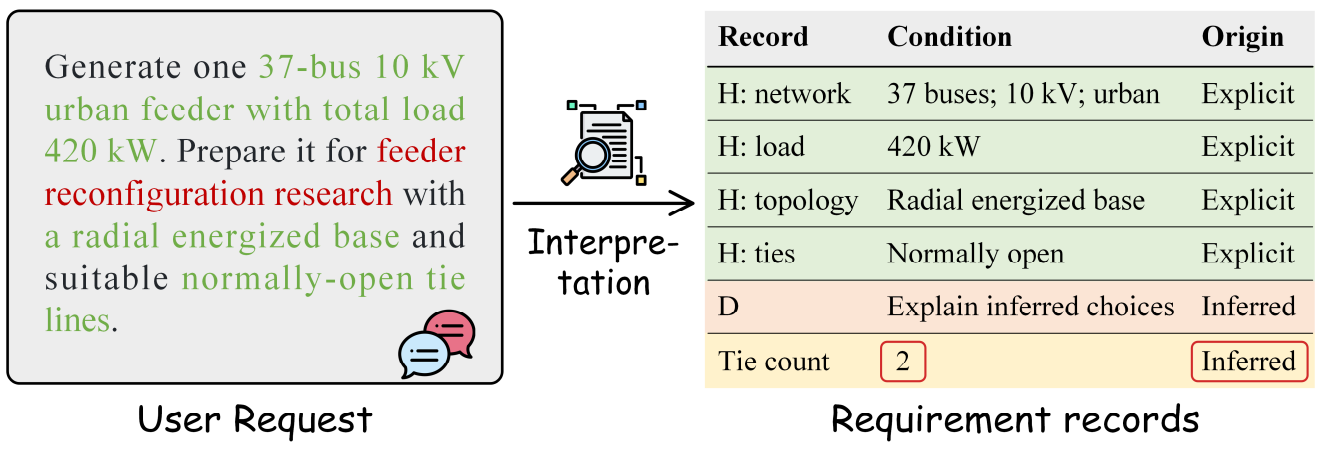

| Record | Condition | Origin |
| --- | --- | --- |
| H: network | 37 buses; 10 kV; urban | Explicit |
| H: load | 420 kW | Explicit |
| H: topology | Radial energized base | Explicit |
| H: ties | Normally open | Explicit |
| D | Explain inferred choices | Inferred |
| Tie count | 2 | Inferred |

Fig. 2. Interpretation of a user request into requirement records. Green text denotes network conditions and red text the research objective. H denotes hard requirements and D deliverables. The tie count and explanation of inferred choices are added by the interpreter.

## *B. Framework Overview*

As shown in Fig. 1, GridGen-Agent comprises four stages coordinated by the LLM agent. First, requirement interpretation records explicit conditions and inferred design choices. Second, task planning specifies the modeling steps and tool sequence for generation, revision or electrical response design. Third, engineering execution constructs the requested network or modifies an existing model within the permitted scope. Finally, the evaluator checks structural consistency and requirement satisfaction, using Alternating Current (AC) power flow to assess operating limits and prescribed perturbations to measure electrical responses. The agent uses validation diagnostics to select the correction stage while preserving the user's explicit requirements. Accepted models are exported and reloaded for verification against the same criteria.

## *C. Intent Interpretation*

The interpreter translates the user request into engineering conditions that define the subsequent modeling task. Explicit requirements are distinguished from inferred design choices so that missing details can be resolved within the limits imposed by the user. The resulting conditions are organized into a common specification, which provides the basis for task planning and the criteria against which the generated model is evaluated.

### *1) Network Requirements*

The interpreter associates network requirements with the components and operating states to which they apply. In the feeder example in Fig. 2, the bus count and total demand constrain the entire network, whereas radiality is evaluated on its energized branches. Accordingly, the model description retains both radiality and normally open tie lines because the latter lie outside the energized branch set used for the radiality check.

### *2) Research Purposes*

When the request specifies a research objective, the interpreter derives the required study conditions from Table I, including coordination between Medium Voltage (MV) and Low Voltage (LV) networks. For a Photovoltaic (PV) capacity comparison, fixed feeder parameters and PV connection sites provide a common basis for evaluating changes in bus voltages and feeder-head power flow as installed capacity varies. The inferred conditions are checked against the explicit network requirements and the selected representation to maintain consistency with the requested model.

TABLE I
MODEL SUPPORT FOR RESEARCH PURPOSES

| Research Purpose | Model Support |
| --- | --- |
| Power flow and voltage | Network parameters and voltage profiles |
| PV integration | Fixed PV sites, capacity, voltage and reverse flow |
| Phase balance | Phase loads and single-phase laterals |
| Loss and loading | Demand levels, losses and equipment loading |
| Reconfiguration | Radial base with normally open ties |
| Power transfer | Meshed grid, transfer buses and branch flows |
| Topology analysis | Connectivity, degrees and cycles |
| Spatial loads | Uniform, downstream, clustered or dispersed |
| MV–LV coordination | Transformers, voltage levels and phase paths |
| Line installation | Overhead, buried and ducted LV equipment |

### *3) Specification Compilation*

The interpreted conditions are organized into the structured specification in (2), with each condition linked to the model property and acceptance rule used for verification. For numerical requirements, the target is recorded in the corresponding units as a prescribed value or interval. If the request defines an electrical response target, the perturbation and observation locations are recorded together with the target interval, establishing the measurement conditions and acceptance criterion for subsequent evaluation. In revision tasks, the specification also identifies the permitted changes and the properties of the parent model that must be preserved. By retaining the source of each condition, it distinguishes fixed requirements from design choices that remain adjustable during planning. In the example in Fig. 2, the inferred count of two normally open ties can be revised while preserving the explicit requirement that such ties be included.

## *D. Task Planning*

The planner converts the structured specification into a task plan by selecting a construction workflow for the network representation and ordering the required engineering operations according to their input dependencies. For a PV capacity comparison, construction of the shared feeder precedes the operating cases that use it as a common input. In revision tasks, the saved parent model provides the starting point, while its protected properties constrain the planned operations.

Before execution, the plan is checked against the prerequisites of the selected operations, including whether a hierarchical bus allocation accommodates both voltage levels and transformer connections within the specified total count. If a prerequisite is violated, the diagnostic identifies the affected operation and explains the failure so that the agent can revise the relevant step while retaining the explicit requirements.

## *E. Grid Model Construction*

### *1) Distribution Networks*

For a geographical feeder, physical bus coordinates determine which connections satisfy the prescribed distance limits. If these connections form a connected graph, its minimum spanning tree defines a radial operating topology that is preserved when normally open switching ties are added. The plan can also specify a parameterized trunk and branch structure or adopt a topology derived from a reference network. In feeders serving dispersed rural settlements, a common trunk supplies the local branches within each settlement. To allocate the specified total demand among the load buses, the tools normalize positive weights that reflect the requested spatial load distribution. At multiphase buses, this allocation extends to the available phases as

$$
\begin{aligned}
p_i &= \frac{p_{\text{tot}} w_i}{\sum_{j \in V_L} w_j}, \\
p_{i\varphi} &= \frac{p_i a_\varphi}{\sum_{\psi \in \Phi_i} a_\psi},
\end{aligned}
\tag{4}
$$

where $p_{\text{tot}}$ denotes the specified total active demand and $V_L$ is the set of load buses over which the weights $w_i$ are normalized. At bus $i$, the phase weights $a_\varphi$ are normalized over the available phases $\Phi_i$ to obtain the phase demand $p_{i\varphi}$, from which reactive demand follows at the specified power factor. For this allocation to be consistent with the feeder connections, every supplied phase must have a continuous path to the source.

Initial conductor sizing uses downstream current and voltage-drop estimates to select among types compatible with the terminal voltages and phase connections. The selected conductor supplies the current rating and the impedance per unit length used to calculate branch impedance from the physical line length. For hierarchical feeders, the bus allocation across the MV and LV sections includes the transformer endpoints. Transformers are selected to match the voltages and phases at these endpoints, with initial ratings based on downstream demand and PV capacity.

### *2) Transmission Networks*

Within the requested bus and branch counts, spatial meshes use distance-weighted connections to form loops. Generator placement follows the requested sites or, when these are unspecified, starts from the slack bus and adds generators at buses maximizing the minimum graph distance from the selected sites. After separate normalized weights allocate bus demand and initial active generation, Direct Current (DC) power flow guides the selection of line types and parallel circuit counts for the nominal voltage. The selected line type provides impedance, charging and rating data as a consistent set, while physical line lengths and circuit counts determine the equivalent branch parameters on a common per-unit base for AC evaluation.

### *3) Study Configuration*

When a study compares operating points, the task plan identifies the quantities to vary on a common network model with fixed topology and line equipment. Scaling active and reactive demand by the same multiplier at every load bus preserves local power factors and relative load allocation. At each PV operating point, the specified fraction of unscaled base demand determines the capacity to be distributed using fixed site weights. AC power flow gives the bus voltages, feeder losses and line loading for each operating point. Comparison of the saved cases with the base feeder verifies the prescribed injection changes and the properties held fixed across the study.

### *4) Electrical Response Design*

To meet prescribed electrical response intervals, the tools adjust a reference model $G_0$ using responses to active or reactive injection perturbations. These perturbations are balanced at the source in distribution networks, whereas transmission transfers apply matched injections and withdrawals at the specified buses. For a monitored voltage or branch flow $y$, the response associated with requirement $k$ is calculated by central finite differences and normalized as

$$
\begin{aligned}
r_k(G;h) &= \text{Agg}_k \left( \left| \frac{y(G,+h) - y(G,-h)}{2h} \right| \right), \\
z_k(G) &= \frac{r_k(G;h)}{r_k(G_0;h)},
\end{aligned}
\tag{5}
$$

where $h$ is the perturbation magnitude and $\text{Agg}_k$ denotes the prescribed mean or maximum of the absolute response components. Measurements at the same locations and phases are used to compare candidates against the prescribed bounds $l_k \leq z_k(G) \leq u_k$. For relative targets, normalization requires a valid reference response above the numerical tolerance, whereas absolute targets are evaluated directly in their specified units.

Within the permitted parameter bounds, candidate changes include compatible equipment replacement and adjustments to physical geometry. Changes to topology or load allocation are considered when permitted by the requirements. For distribution networks, shared-path resistance and reactance provide an estimate of the change in voltage response, while DC power flow estimates the transfer response for transmission networks. After duplicate models and changes outside the permitted scope are excluded, the estimated deviations from the target intervals determine the order of AC evaluation.

AC evaluation tests all response targets and base-case operating limits on the same candidate, which must also retain the required properties. For final verification, the responses are measured again at $h/2$ using $r_k(G_0; h)$ as the common reference for relative targets. Acceptance requires the signed response components at $h$ and $h/2$ to agree within the prescribed tolerance, with all targets satisfied at both step sizes.

## *F. Model Evaluation*

The evaluator checks the component counts and connectivity of each candidate against the recorded requirements. For distribution feeders, this requires a continuous supply path to every energized load phase. After verifying voltage compatibility at equipment terminals, the evaluator uses a converged AC power flow solution to assess bus voltages and equipment loading. Loading is measured against the applicable rating using phase currents for distribution lines and apparent power for transmission branches. The same candidate must satisfy any additional requirements, including response targets measured under the prescribed perturbations and properties retained from the parent model during revision.

To verify the exported network, the evaluator reloads distribution models in OpenDSS and evaluates transmission models exported in MATPOWER format using PYPOWER. The reloaded network is compared with the accepted model and checked against the electrical limits.

## *G. Feedback-Guided Revision*

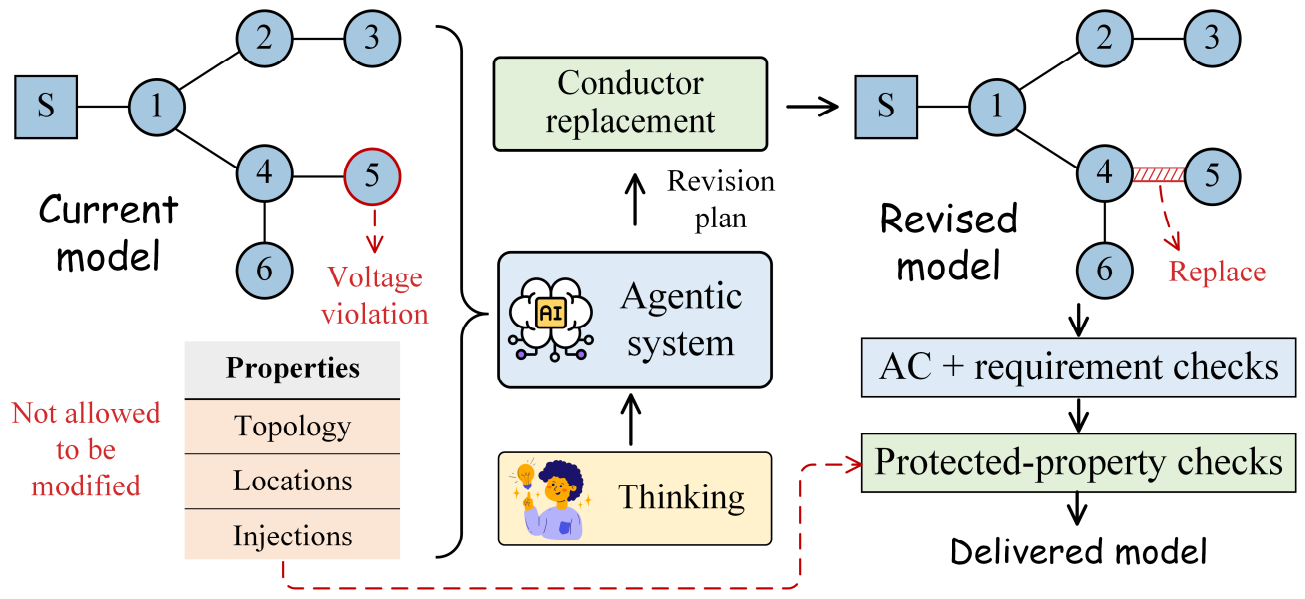

Fig. 3. Conductor replacement on line 4–5 to address the voltage violation at bus 5. Acceptance requires electrical feasibility and requirement satisfaction while preserving network topology, bus locations and nodal injections. S denotes the source bus.

The agent uses validation diagnostics to identify the source of failure and select the corresponding correction stage. Disagreement with the request requires review of its interpretation, whereas invalid tool inputs require revision of the planned operation. Both can be detected during planning checks before network construction. For structural or electrical violations in a constructed model, the agent selects permitted network changes, as illustrated by the conductor replacement in Fig. 3. User-requested revisions follow the same protection rules, with admissible changes defined by the current request. Revision of the parent model is expressed as

$$
\begin{aligned}
&G_c = U\left(G_p, a\right), a \in A, \\
&\psi_p\left(G_c\right) \simeq_p \psi_p\left(G_p\right), \forall p \in P,
\end{aligned}
\tag{6}
$$

where $U$ applies action $a$ to parent $G_p$ to obtain $G_c$, subject to the permitted action set $A$. The protected property $p$ is evaluated by $\psi_p$, with $\simeq_p$ denoting exact agreement or agreement within the specified tolerance. During successive revisions, the candidate is checked against all retained parent requirements. In response design, geometry and equipment changes are measured from the original reference to bound cumulative changes.

The candidate model is evaluated against the acceptance criteria in Section II-F. If validation fails, the retained model remains available for further revision within the execution budget. Revision records link candidates to their parent models and document the applied changes and evaluation results. When the budget is exhausted, the system reports the requirements that remain unsatisfied.

## *H. Verified Experience Memory*

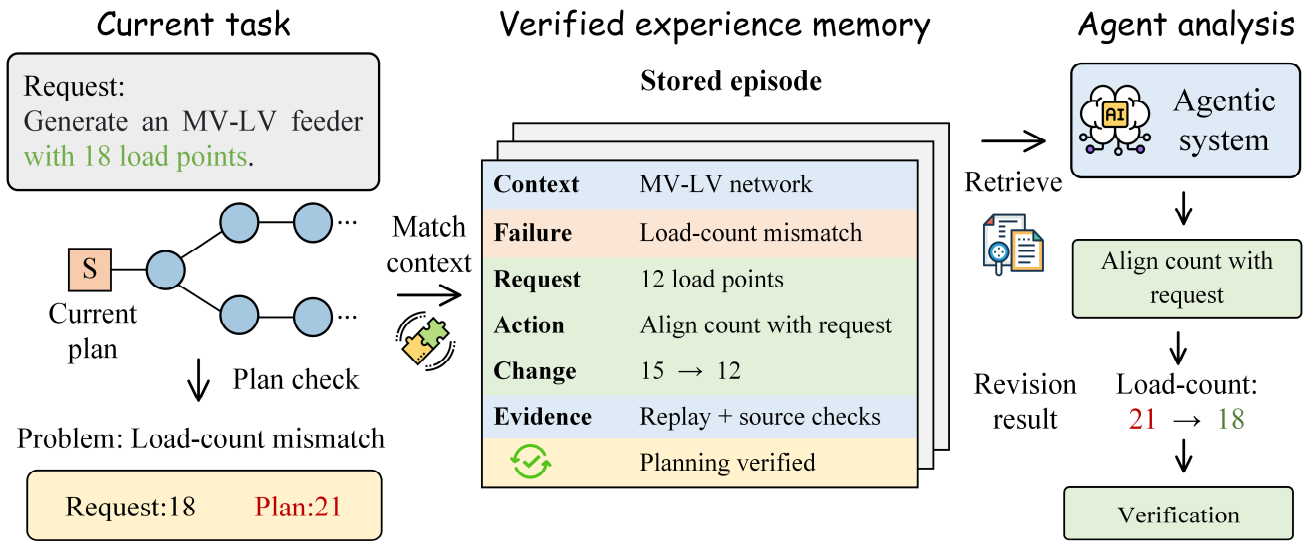

Fig. 4. Reuse of verified experience after a planning check fails. The stored action corrects a historical load count from 15 to 12. For the current task, the agent applies the same action using the requested count of 18 and verifies the revised plan.

Following a planning failure, the agent searches for verified experience that can guide correction of the proposed operation. This includes failures caused by disagreement between the interpreted requirements and the source request. As illustrated in Fig. 4, the stored record links a failed plan and corrective action to the diagnostic and verification evidence. Admission requires reproduction of the original failure and evaluation of the correction against the source requirements. Planning verification confirms execution prerequisites and agreement with the request, whereas delivery verification additionally checks the exported model and operating limits. Successful corrections and reproducible unsuccessful attempts are retained to rank candidate actions.

The stored records are matched to the current network representation and failure diagnostics, subject to compatibility with the implementation and the equipment catalog and solver versions. The agent retains a record if its evidence remains valid and its action is permitted for the current task. Since numerical targets are supplied by the current request, they are excluded from the retrieval key. The agent groups the eligible records by corrective action and calculates an action score from the verified planning outcomes,

$$\rho_a = \frac{n_a^{+} + 1}{n_a + 2}, \tag{7}$$

where $n_a^{+}$ counts verified successful planning corrections for action $a$ and $n_a$ counts all eligible observations of that action. The added counts smooth the success-rate estimate for actions with few observations, while delivery-verified outcomes resolve ties between equally ranked actions. Based on the ranked actions and representative corrections, the agent revises the failed plan using targets from the current request and verifies the result against its requirements. The stored evidence permits records to be replayed and invalidated when their underlying conditions change, while further verified runs can update the memory during experience acquisition.

## III. CASE STUDIES

### *A. Experimental Setup*

GridGen-Agent is implemented in Python using LangChain and LangGraph, with Qwen3.7-Plus as its default backbone. Electrical evaluation uses OpenDSS for distribution models and PYPOWER for transmission models. The LLM-based baseline and backbone comparisons use 1000 generation tasks per method or backbone. The baseline requests cover radial distribution and meshed transmission networks with 23–223 buses, including unbalanced and multivoltage distribution cases. For the diversity experiment, each of four requests is interpreted once, after which its verified plan is executed with 100 distinct construction seeds. The memory evaluation comprises 600 planning-error tasks per memory setting.

### *B. Baseline Comparison*

We compare GridGen-Agent with two rule-based methods and six LLM-based baselines. CP-SyNet [9] constructs distribution feeders from user-selected configurations, while AutoSynGrid [10] generates synthetic transmission networks. The zero-shot LLM constructs a model in one attempt, whereas LLM+feedback permits up to two revisions using validation results. For tool-augmented generation, Ni-TA [22] combines topology rules with LLM-based parameter initialization and power flow feedback, while Deng-TA [23] uses external construction and refinement tools. The fine-tuned baselines, Deng-FT [25] and Zhou-FT [27], use progressive and physics-guided fine-tuning, respectively. Qwen3.7-Plus serves the training-free LLM-based methods and Qwen3-8B the fine-tuned methods. GridGen-Agent permits 24 LLM calls and 180 s per request. Within each user turn, up to eight coordinating LLM calls and 12 tool calls are permitted. The total LLM budget also includes calls within tools.

The LLM-based methods use the same 1000 requests, while CP-SyNet and AutoSynGrid use the applicable distribution and transmission subsets. The five rates in Table II measure the fractions of evaluated requests satisfying the corresponding criteria, with missing or unparseable outputs counted as failures. The Power Flow Convergence Rate (PFCR) quantifies convergence, whereas the Electrical Feasibility Rate (EFR) additionally accounts for operating limits. The Structural Constraint Satisfaction Rate (SCSR) quantifies satisfaction of requested component counts and operating topology. The Parameter Constraint Satisfaction Rate (PCSR) concerns specified electrical quantities, including nominal voltage and total demand. The Customization Constraint Satisfaction Rate (CCSR) measures satisfaction of all task-specific conditions in the same delivered model.

TABLE II
GENERATION PERFORMANCE ACROSS METHODS

| **Model** | PFCR | EFR | SCSR | PCSR | CCSR |
| --- | --- | --- | --- | --- | --- |
| CP-SyNet | 1 | 0.98 | 1 | 0 | 0 |
| AutoSynGrid | 0.95 | 0 | 0 | 0 | 0 |
| Zero-shot LLM | 0.63 | 0.07 | 0.98 | 0.01 | 0.01 |
| LLM+feedback | 0.85 | 0.65 | 0.99 | 0.12 | 0.12 |
| Deng-TA | 0.89 | 0.78 | 0.64 | 0.02 | 0.01 |
| Ni-TA | 1 | 0.23 | 0.63 | 0.01 | 0.01 |
| Deng-FT | 0.98 | 0.84 | 0.85 | 0.12 | 0.07 |
| Zhou-FT | 0.99 | 0.87 | 0.87 | 0.11 | 0.08 |
| GridGen-Agent | 1 | 1 | 1 | 1 | 1 |

Within the stated budget, every GridGen-Agent model in Table II yields a converged power flow within the operating limits. CP-SyNet reaches 98% EFR on its distribution subset. AutoSynGrid achieves 95% PFCR on its transmission subset despite an EFR of zero, illustrating that convergence alone is insufficient for accepting the operating point. Deng-TA reaches 92% EFR for transmission and 63% for distribution. With diagnostic feedback, direct LLM generation shows the reverse pattern, reaching 99% EFR for distribution and 30% for transmission.

For customization, CP-SyNet matches every requested structure on its distribution subset but has zero PCSR because its assigned loads can sum to a demand different from the requested total. In some initial zero-shot distribution outputs, total demand is roughly 1,000 times the requested value, consistent with a kW/MW conversion error. Feedback identifies these deviations, although the LLM must still reconcile the matrix entries with the requested total. LLM+feedback reaches 12% CCSR, compared with 1% for the tool-augmented baselines and 7–8% for the fine-tuned baselines. The fine-tuned baselines achieve EFRs of 84–87% but PCSRs of 11–12%, indicating limited generalization to combined requirements involving exact total demand and compatibility between voltage levels and equipment. The tool-augmented baselines separate topology construction from power-flow correction without consistently linking both stages to the complete request. Consequently, feasibility-driven corrections leave structural or parameter mismatches unresolved across distribution and transmission tasks. GridGen-Agent reaches 100% CCSR, with structured requirements linking task planning to final verification and preserving the same constraints throughout construction and correction.

### *C. Customized Power Grid Model Generation*

To validate the customization capability of the proposed framework, we present representative distribution and transmission cases. These cases progress from properties that can be checked directly in the network model to research requirements assessed through operating comparisons and measurements of electrical responses under specified perturbations.

### *1) Basic Requirements*

As shown in Fig. 5, the 37-bus distribution feeder and 137-bus transmission network satisfy the requested bus counts and voltage levels, with total demands of 420 kW and 650 MW, respectively. Nodal demands vary among load buses in both models, while their sum remains equal to the requested total. Thus, aggregate demand is controlled without requiring a uniform allocation among individual buses.

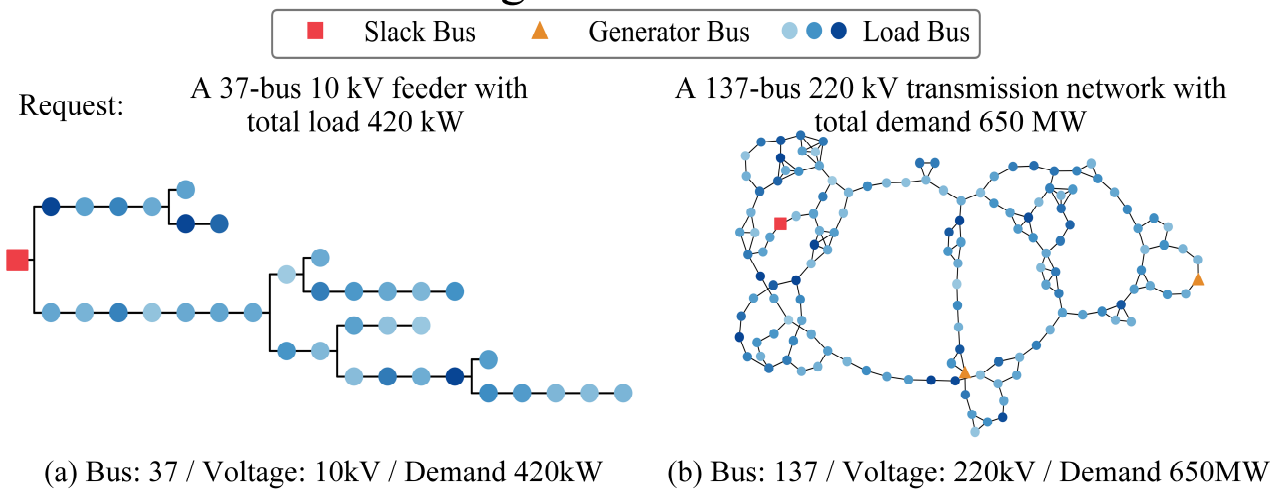

Fig. 5. Distribution and transmission models generated with specified bus counts, voltage levels, and total demands: (a) radial distribution feeder; (b) meshed transmission network. Darker blue indicates higher nodal demand within each network.

### *2) Spatial Configuration*

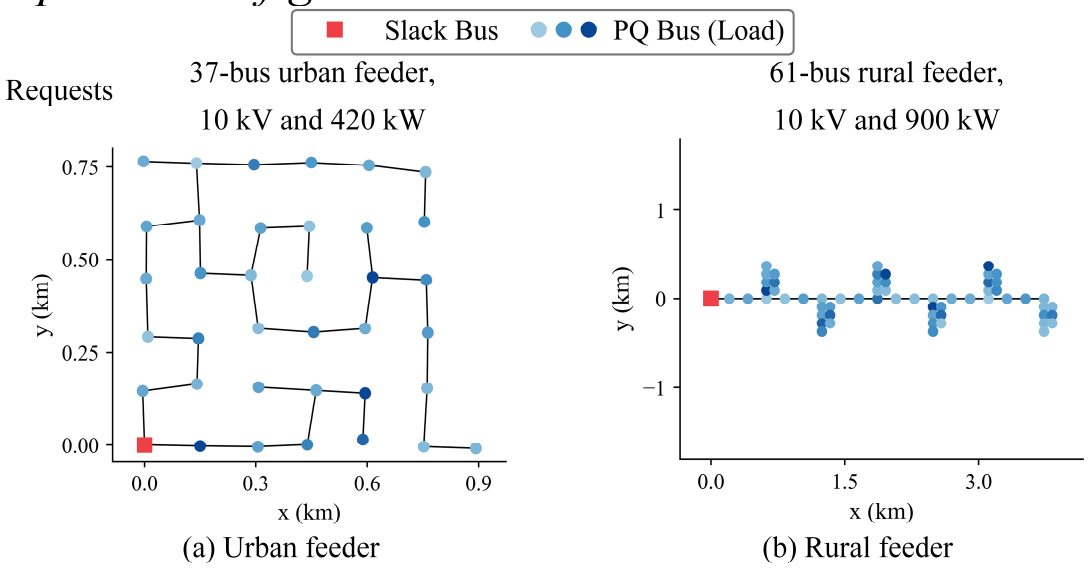

Fig. 6. Spatial configurations of generated feeders: (a) compact urban network, (b) rural network supplying clustered settlements along a main trunk. Bus positions follow the geographical coordinates recorded in each model.

As shown in Fig. 6(a), the compact urban feeder connects nearby load buses through short branches, whereas the rural feeder in Fig. 6(b) supplies clustered loads in six settlements along a common trunk. The rural request specifies the bus count, nominal voltage and total demand, leaving the number of settlements to be determined by the system.

### *3) Feeder Scenarios*

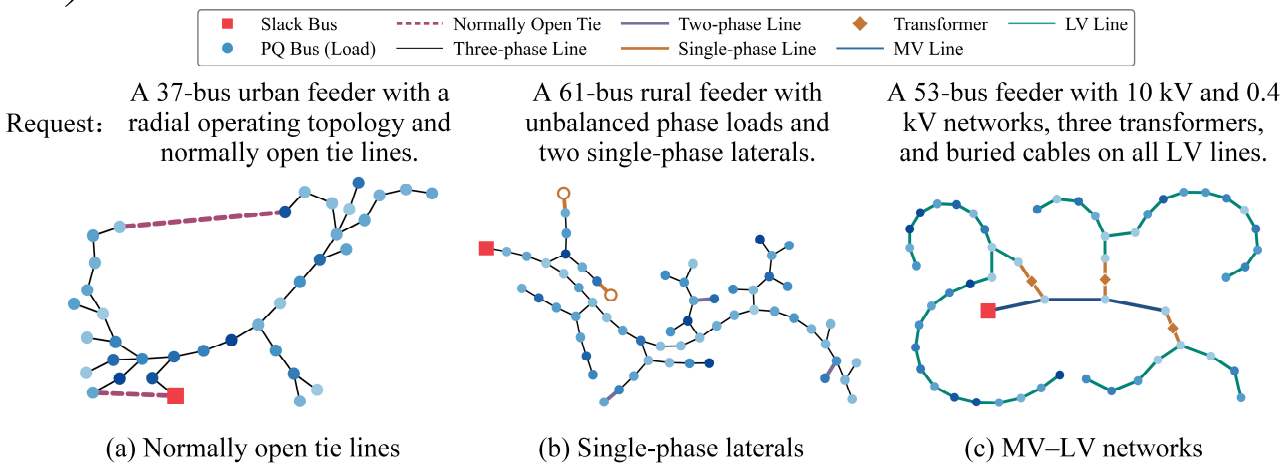

Fig. 7. Generated feeders with specified scenario characteristics: (a) radial operation with normally open ties, (b) mixed-phase construction with two single-phase laterals, (c) medium- and low-voltage networks connected through transformers.

As shown in Fig. 7(a), two normally open ties provide switching alternatives for the 37-bus urban feeder while its 36 energized branches retain radial operation. In the rural case in Fig. 7(b), customization concerns the phases available to each load. The network includes two single-phase laterals together with two- and three-phase lines. The exported phase connections are checked to ensure that each lateral load has a continuous supply path on its connected phase to the source.

For the multivoltage feeder in Fig. 7(c), three transformers connect the 10 kV network to 0.4 kV branches. Verification of the requested 53-bus total accounts for four MV buses and 49 LV buses across the two voltage levels. Transformer terminal voltages are checked against the nominal voltages of the connected buses to ensure compatible connections. The drawing distinguishes the voltage levels by branch color, while the LV equipment records specify the underground cables required by the user.

### *4) Research Objectives*

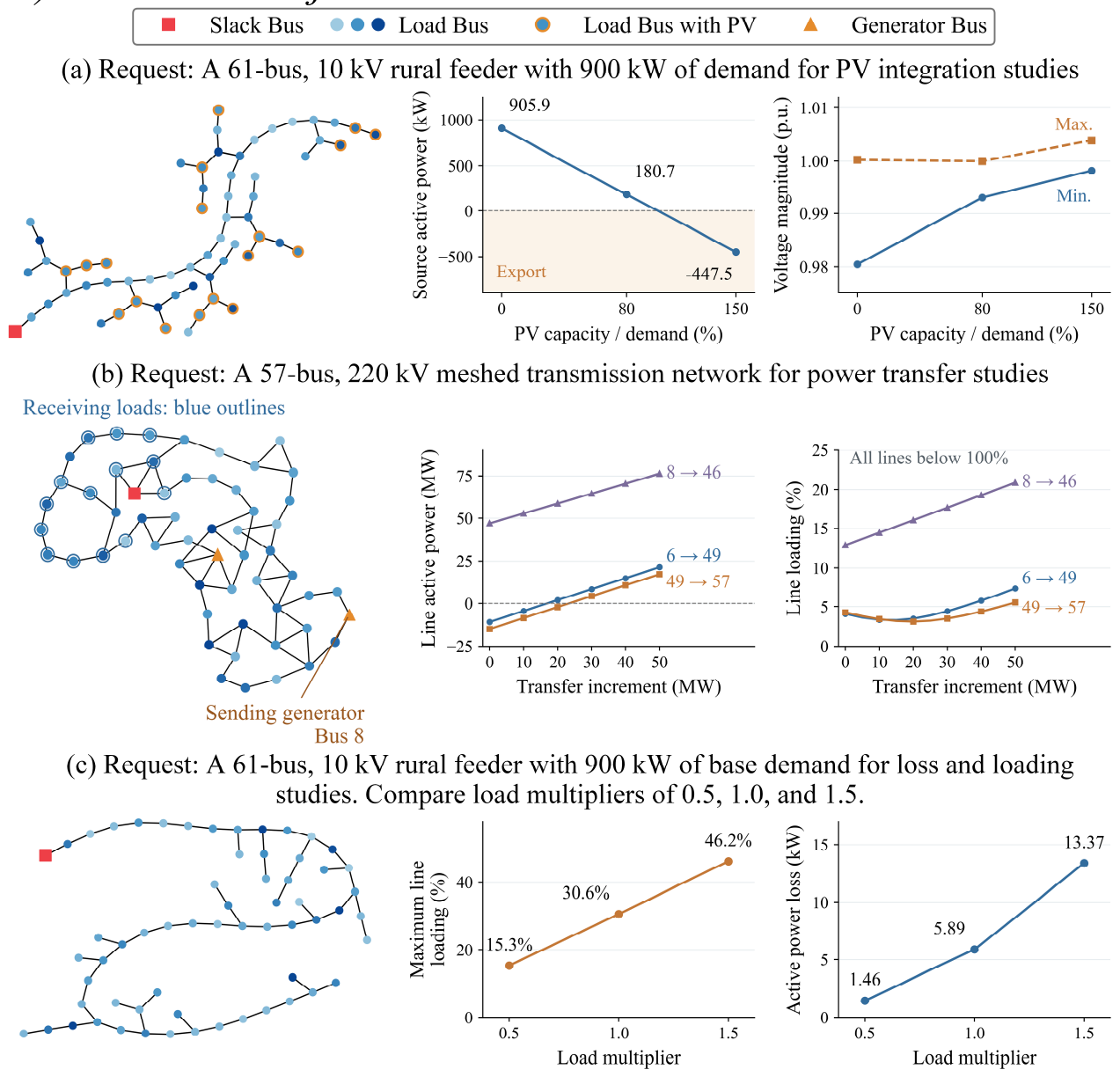

Fig. 8. Generated networks and operating comparisons for (a) PV integration, (b) power transfer, and (c) demand variation. Topology and line equipment remain fixed within each study. PV capacity varies at fixed sites in (a), generation at bus 8 increases with demand at the outlined receiving buses in (b), and a common multiplier scales nodal demand in (c). Negative source power denotes export. The three branches with the largest flow changes are shown in (b).

For the PV integration study in Fig. 8(a), installed capacity is varied on the same 61-bus feeder using 18 fixed candidate sites. Increasing capacity from zero to 150% of base demand changes the source power from an import of 905.9 kW to an export of 447.5 kW, while minimum bus voltage rises from 0.9804 to 0.9982 p.u. The three operating points retain the same connection locations, allowing the capacity effects to be examined along unchanged supply paths.

To evaluate the requested 57-bus meshed transmission model, we increase generation at bus 8 by up to 50 MW and distribute an equal demand increase among 14 receiving buses in proportion to their base loads. The three branches with the largest changes in active power flow among the 76 branches are shown in Fig. 8(b). Two branches experience flow reversal, whereas loading increases on branch 8–46. All sampled transfers satisfy the recorded operating checks, with the highest branch loading at 50 MW equal to 20.9% of its rating. Over the tested range, power is redistributed among parallel paths while every branch remains within its thermal rating.

For the loading study in Fig. 8(c), demand is varied on a fixed feeder with unchanged conductors. As demand increases from half to full base load, maximum line loading rises from 15.3% to 30.6%, while active losses increase from 1.46 to 5.89 kW. The approximately fourfold loss increase is consistent with the squared-current dependence of resistive losses. With demand at 1.5 times the base value, maximum line loading and active losses reach 46.2% and 13.37 kW, respectively. Across these studies, retaining the network and equipment provides a common basis for comparing the electrical effects of the prescribed injection changes.

#### *5) Electrical Response*

The response design tool is evaluated on 118 tasks with verified feasible targets across 35 networks. The 48 Q–V and 48 P–V tasks share 24 distribution networks with 23–79 buses at 6, 10 and 20 kV. The 22 transfer tasks use 11 transmission networks with 57–237 buses. Search is limited to 160 AC power-flow calls per task, excluding reference measurements and final verification. Mean search costs are 60.8 calls for Q–V and 45.8 for P–V. For transfer tasks, the mean increases from 24.0 calls with one probe to 43.6 with two. All exported networks satisfy their response targets and retained model constraints, including electrical limits. Final verification confirms target satisfaction at both the original and halved perturbation steps.

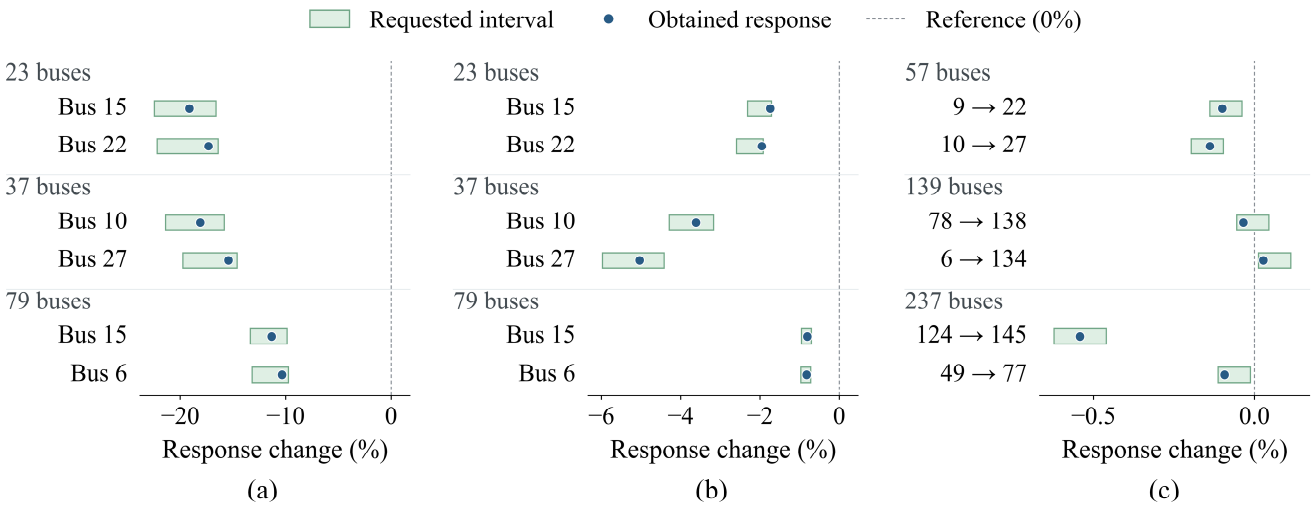

Fig. 9. Achieved changes in sensitivity to (a) active injections, (b) reactive injections and (c) power transfers. Markers show measured responses and green intervals denote the requested ranges.

In the nine representative tasks in Fig. 9, each model must satisfy two response intervals simultaneously. The plotted percentage change is $100(z_k - 1)$, where $z_k$ is the normalized response in (5). For the 37-bus feeder, the same parameter adjustment reduces voltage sensitivity to active injection by 18.1% at bus 10 and 15.4% at bus 27. The transfer cases include both increases and decreases in branch-flow response. Because a network adjustment affects several measured responses, satisfying both intervals verifies the requested combination of electrical characteristics. The reported changes correspond to the prescribed targets within the allowed adjustment scope.

### *D. Generation Diversity and Controllability*

We evaluate generation diversity and controllability using four combinations of layout and load allocation, with 53 buses, 10 kV nominal voltage and 1000 kW total demand. Groups A and B use compact layouts, whereas groups C and D use elongated layouts. Heterogeneous loading is assigned to A and C, while downstream-heavy loading is assigned to B and D. The verified plan for each group is executed with 100 distinct construction seeds. The Principal Component Analysis (PCA) uses eight standardized features: leaf and branch fractions, mean depth and path length, total line length, load depth, and the coefficients of variation of demand and line length.

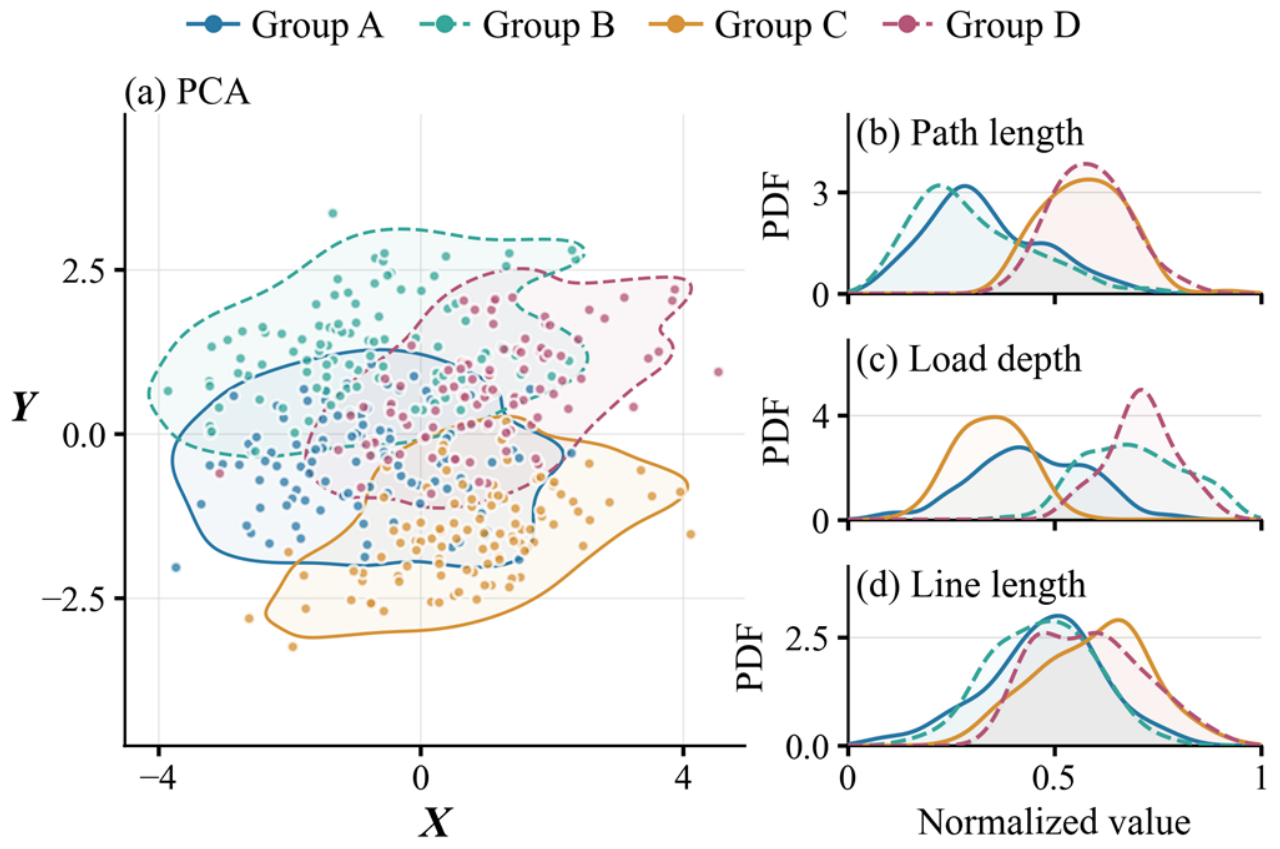

Fig. 10. Feeder distributions under four fixed requirements. (a) PCA with 90% density contours. (b)–(d) Probability Density Functions (PDFs), with one pooled normalization range per property shared by all groups. Physical scales are reported in Table III.

TABLE III
WITHIN-GROUP VARIATION IN FEEDER PROPERTIES
WITHIN-GROUP MEDIAN (INTERQUARTILE RANGE)

| Metric | A | B | C | D |
| --- | --- | --- | --- | --- |
| Mean path (km) | 1.605 (0.386) | 1.543 (0.384) | 2.162 (0.283) | 2.181 (0.255) |
| Load depth | 0.556 (0.082) | 0.653 (0.075) | 0.521 (0.051) | 0.665 (0.037) |
| Line length (km) | 7.424 (0.053) | 7.421 (0.058) | 7.465 (0.063) | 7.457 (0.070) |

TABLE IV
BETWEEN-GROUP COMPARISONS OF FEEDER PROPERTIES

| Metric | Contrast | Mean difference [95% CI] | Adjusted p |
| --- | --- | --- | --- |
| Mean path (km) | C−A | 0.494 [0.428, 0.561] | $<0.001$ |
| | D−B | 0.587 [0.518, 0.652] | $<0.001$ |
| Load depth | B−A | 0.099 [0.085, 0.113] | $<0.001$ |
| | D−C | 0.144 [0.135, 0.152] | $<0.001$ |

All 400 feeders satisfy the recorded requirements and electrical checks. With source identity retained and other bus labels ignored, topology comparison identifies 100 distinct structures per group. The within-group dispersion in Fig. 10(a) accompanies the variation in physical properties in Fig. 10(b)–(d), quantified by the Interquartile Ranges (IQRs) in Table III. Thus, repeated execution of a verified plan changes the actual supply routes and load placements while preserving the required network size and total demand.

With the load allocation policy fixed, elongated layouts shift mean source-to-bus paths toward larger values in Fig. 10(b). Under either layout, downstream-heavy loading increases the normalized load depth in Fig. 10(c), defined as the demand-weighted mean bus depth divided by the maximum depth. For Table IV, 95% Confidence Intervals (CIs) use 19,999 bias-corrected and accelerated bootstrap resamples. Two-sided p-values use 99,999 permutations with Holm correction over four reported contrasts and four additional diagnostic comparisons. All four reported CIs exclude zero, with adjusted p-values below 0.001. These between-group comparisons show that the requested changes affect the corresponding feeder properties.

The total line-length medians differ by less than 0.6% across groups, despite the visible separation on the normalized scale in Fig. 10(d). Therefore, feeders with comparable total line length can have different source-to-bus paths and demand locations. Together, the distributions and tables demonstrate control of the requested properties while retaining structural and parameter variation within each condition.

## *E. Feedback-guided Model Revision*

The two independent revision plans in Fig. 11 start from the same 51-bus radial feeder, which initially supplies 160 kW of demand and has 24 kW of PV installed at 15 load buses. Under the first plan, total demand increases by 15% to 184 kW as the phase shares are reassigned to 35:35:30. With injections at the 15 PV sites held fixed, phase A demand decreases from 80 to 64.4 kW, reflecting the reduction in its allocated share despite the overall demand growth. The current ratings of the three specified conductors increase from 180 to 320 A, while all 50 connections and the conductors of the remaining 47 lines are preserved.

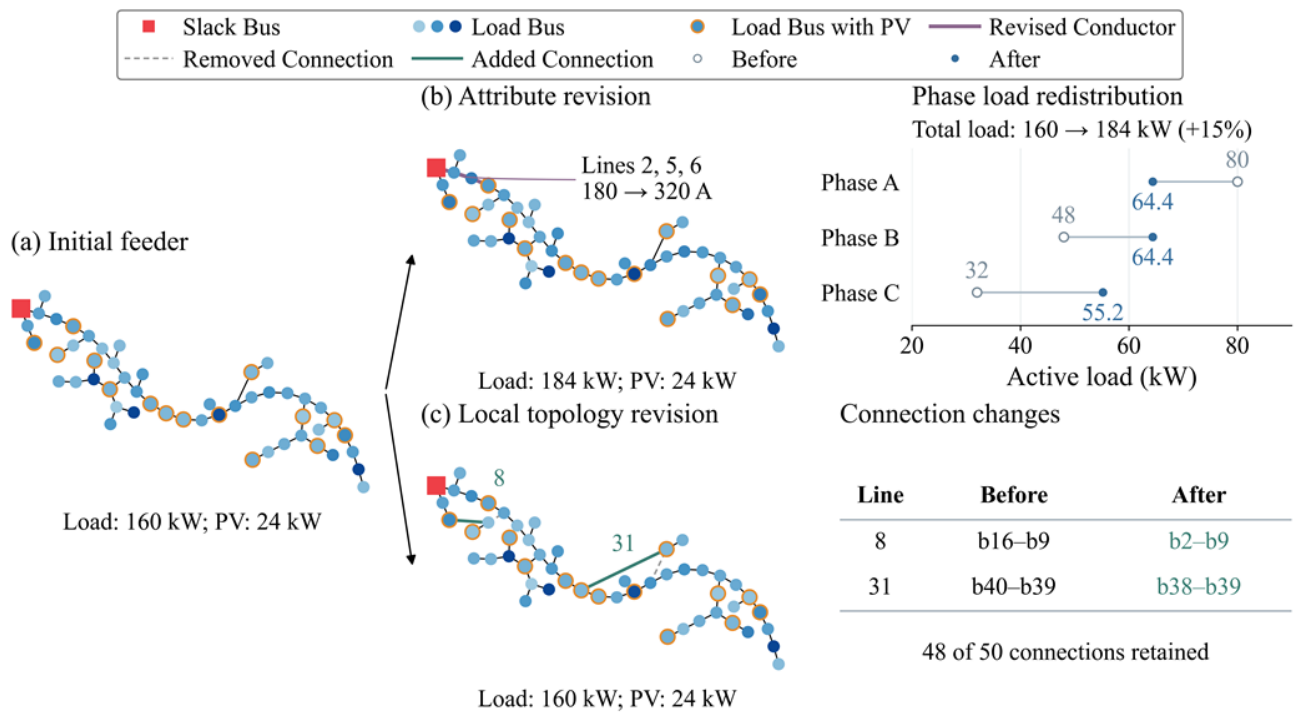

Fig. 11. Independent attribute and local topology revisions of a common initial feeder.

For the second plan, two laterals are reconnected at their existing bus locations, retaining their internal branches and 48 of the original 50 connections. The reconnection changes the upstream attachment of each lateral while its downstream buses remain together and nodal injections throughout the feeder are preserved. The affected lines retain their original conductors, with lengths recalculated from the revised endpoints. The original load and equipment records are retained for direct comparison with the parent, while the revised feeder remains connected and radial.

In the three-phase power-flow checks, both revised feeders converge with bus voltages within 0.93–1.07 p.u. The line currents remain below their ratings, with voltage unbalance below 2%. Comparison with the parent confirms that the requested changes are confined to the permitted properties. With bus locations fixed, line-length changes result solely from reconnection.

Complementing the requested revisions, the archived constrained-repair tests cover 40 distinct urban and rural parent feeders with 14–91 buses, comprising 20 equipment-attribute repairs and 20 local topology repairs. Both repair types achieve 100% target satisfaction and full acceptance while preserving every protected attribute. The saved results pass all 13 electrical checks, covering convergence, voltage limits, line and transformer loading, voltage unbalance and power balance. For every topology repair, comparison with the parent confirms an actual change in network connections.

## *F. Effect of Verified Experience Memory*

We evaluate the effect of verified experience on planning recovery in a separate experiment with 600 failed plans per setting, divided equally between parameter and interpretation errors. Parameter errors concern tool input constraints, whereas interpretation errors concern agreement between the proposed plan and the request. Both categories are assessed at the planning stage. No Memory uses the current request and diagnostic feedback, while Fixed Expert Guidance adds predefined expert instructions. Verified Experience Memory retrieves compatible historical corrections from a snapshot frozen before testing. The recovery rates and mean token consumption in Table V concern this correction experiment; final model acceptance is evaluated in the generation benchmark.

TABLE V
PLANNING RECOVERY WITH DIFFERENT MEMORY SETTINGS

| **Memory Setting** | Parameter-Error Recovery | Interpretation-Error Recovery | Planning Recovery Rate | Mean Tokens |
| --- | --- | --- | --- | --- |
| No Memory | 100% | 6.7% | 53.3% | 78,925 |
| Fixed Expert Guidance | 100% | 12.7% | 56.3% | 72,886 |
| Verified Experience Memory | 100% | 95.3% | 97.7% | 73,044 |

Since all three settings recover from parameter errors, the observed benefit of memory is concentrated in interpretation errors. Recovery for this category increases from 6.7% without memory to 12.7% with fixed guidance and 95.3% with verified experience. The diagnostics identify invalid parameter inputs directly, whereas interpretation errors require correcting the mapping from requirements to tool actions. Retrieved experience provides verified corrections for this mapping. The overall recovery rate reaches 97.7%. With memory, mean consumption is 73,044 tokens, close to the 72,886 with fixed guidance and below the 78,925 without memory. These results support selecting verified corrections for the current failure, with higher recovery than general expert guidance at similar mean token use.

## *G. Performance Across Backbone LLMs*

We evaluate the effect of the backbone LLM on final acceptance and the effort required for planning correction, using 1000 generation tasks per backbone within the proposed framework. All four backbones in Table VI achieve 100% final acceptance, whereas first-pass planning success ranges from 34% to 88%. GLM-5 combines the highest first-pass rate with the lowest mean revision count of 0.12. Although DeepSeek-V4.1-Flash-1017 has a lower first-pass rate than Kimi-K2.5, at 34% versus 43%, its mean revision count is also lower, at 0.90 versus 1.18. The different rankings reflect the distinction between initial planning success and the number of corrections required during task execution. Mean token consumption ranges from 97,959 for GLM-5 to 197,481 for Qwen3.7-Plus, covering all LLM interactions during the task, including interpretation and calls within engineering tools. Qwen3.7-Plus achieves a higher first-pass rate of 60% than Kimi-K2.5 and DeepSeek-V4.1-Flash-1017, although its mean token consumption is the highest. Thus, the tested backbones achieve the same final acceptance rate with different planning effort and an approximately twofold difference between the highest and lowest mean token counts.

TABLE VI
GENERATION PERFORMANCE ACROSS BACKBONE LLMS

| **Backbone LLM** | Final Acceptance | First-Pass Planning Rate | Mean Revision Rounds | Mean Tokens |
|---|---|---|---|---|
| Qwen3.7-Plus | 100% | 60% | 0.72 | 197,481 |
| GLM-5 | 100% | 88% | 0.12 | 97,959 |
| Kimi-K2.5 | 100% | 43% | 1.18 | 189,587 |
| DeepSeek-V4.1-Flash-1017 | 100% | 34% | 0.90 | 160,128 |

## IV. CONCLUSION

This paper presents a training-free agentic system in which structured requirements guide task planning and engineering verification for customized grid generation and revision. The case studies demonstrate that the system satisfies the requested model properties and electrical response targets while maintaining operating feasibility. For existing networks, it confines revisions to the permitted scope and preserves protected properties. The system produces diverse models under fixed requirements, while changes in the requested layout and load allocation lead to corresponding shifts in feeder properties. The verified experience memory improves recovery from interpretation-related planning failures. Across the tested backbone LLMs, final acceptance remains consistent despite differences in planning effort and token consumption. Future work will extend the framework to the generation and validation of dynamic power system models for transient stability studies.

## REFERENCES

[1] M. Ali, K. Prakash, C. Macana, M. Q. Raza, A. K. Bashir, and H. Pota, “Modeling synthetic power distribution network and datasets with industrial validation,” Journal of Industrial Information Integration, vol. 31, p. 100407, 2023.

[2] T. Xu, A. B. Birchfield, and T. J. Overbye, “Modeling, tuning, and validating system dynamics in synthetic electric grids,” IEEE Transactions on Power Systems, vol. 33, no. 6, pp. 6501–6509, 2018.

[3] A. B. Birchfield, K. M. Gegner, T. Xu, K. S. Shetye, and T. J. Overbye, “Statistical Considerations in the Creation of Realistic Synthetic Power Grids for Geomagnetic Disturbance Studies,” IEEE Trans. Power Syst., vol. 32, no. 2, pp. 1502–1510, Mar. 2017, doi: 10.1109/TPWRS.2016.2586460.

[4] A. B. Birchfield, T. Xu, K. M. Gegner, K. S. Shetye, and T. J. Overbye, “Grid Structural Characteristics as Validation Criteria for Synthetic Networks,” IEEE Transactions on Power Systems, vol. 32, no. 4, pp. 3258–3265, Jul. 2017, doi: 10.1109/TPWRS.2016.2616385.

[5] Zhifang Wang, A. Scaglione, and R. J. Thomas, “Generating Statistically Correct Random Topologies for Testing Smart Grid Communication and Control Networks,” IEEE Trans. Smart Grid, vol. 1, no. 1, pp. 28–39, Jun. 2010, doi: 10.1109/TSG.2010.2044814.

[6] J. Kays, A. Seack, T. Smirek, F. Westkamp, and C. Rehtanz, “The Generation of Distribution Grid Models on the Basis of Public Available Data,” IEEE Trans. Power Syst., vol. 32, no. 3, pp. 2346–2353, May 2017, doi: 10.1109/TPWRS.2016.2609850.

[7] C. Mateo et al., “Building Large-Scale U.S. Synthetic Electric Distribution System Models,” IEEE Trans. Smart Grid, vol. 11, no. 6, pp. 5301–5313, Nov. 2020, doi: 10.1109/TSG.2020.3001495.

[8] V. Krishnan et al., “Validation of Synthetic U.S. Electric Power Distribution System Data Sets,” IEEE Trans. Smart Grid, vol. 11, no. 5, pp. 4477–4489, Sep. 2020, doi: 10.1109/TSG.2020.2981077.

[9] L. Wang, J. Halvorsen, S. Pannala, A. Srivastava, A. H. Gebremedhin, and N. N. Schulz, “CP-SyNet: A tool for generating customised cyber-power synthetic network for distribution systems with distributed energy resources,” IET Smart Grid, vol. 5, no. 6, pp. 463–477, Dec. 2022, doi: 10.1049/stg2.12088.

[10] H. Sadeghian and Z. Wang, “AutoSynGrid: A MATLAB-based toolkit for automatic generation of synthetic power grids,” International Journal of Electrical Power & Energy Systems, vol. 118, p. 105757, Jun. 2020, doi: 10.1016/j.ijepes.2019.105757.

[11] S. Soltan, A. Loh, and G. Zussman, “A Learning-Based Method for Generating Synthetic Power Grids,” IEEE Systems Journal, vol. 13, no. 1, pp. 625–634, Mar. 2019, doi: 10.1109/JSYST.2018.2825785.

[12] Y. Li, Z. Zhou, J. Ping, X. Xu, Z. Yan, and J. Wu, “A two-stage AI-powered motif mining method for efficient power system topological analysis,” Applied Energy, vol. 416, p. 127992, Aug. 2026, doi: 10.1016/j.apenergy.2026.127992.

[13] Y. Liu, H. Xie, A. Presekal, A. Stefanov, and P. Palensky, “A GNN-Based Generative Model for Generating Synthetic Cyber-Physical Power System Topology,” IEEE Transactions on Smart Grid, vol. 14, no. 6, pp. 4968–4971, Nov. 2023, doi: 10.1109/TSG.2023.3304134.

[14] Z. Zhou, Y. Li, R. Liu, X. Xu, and Z. Yan, “Unsupervised and controllable synthesizing for imbalanced energy dataset based on AC-InfoGAN,” Applied Energy, vol. 393, p. 126107, Sep. 2025, doi: 10.1016/j.apenergy.2025.126107.

[15] M. Liang, Y. Meng, J. Wang, D. L. Lubkeman, and N. Lu, “FeederGAN: Synthetic Feeder Generation via Deep Graph Adversarial Nets,” IEEE Trans. Smart Grid, vol. 12, no. 2, pp. 1163–1173, Mar. 2021, doi: 10.1109/TSG.2020.3025259.

[16] R. Yan, Y. Yuan, Z. Wang, G. Geng, and Q. Jiang, “Active Distribution System Synthesis via Unbalanced Graph Generative Adversarial Network,” IEEE Trans. Power Syst., vol. 38, no. 5, pp. 4293–4307, Sep. 2023, doi: 10.1109/TPWRS.2022.3212029.

[17] X. He et al., “PowerGrow: Feasible Co-Growth of Structures and Dynamics for Power Grid Synthesis,” in Proceedings of the 32nd ACM SIGKDD Conference on Knowledge Discovery and Data Mining V.1, in KDD ’26. New York, NY, USA: Association for Computing Machinery, Apr. 2026, pp. 428–439. doi: 10.1145/3770854.3780235.

[18] C. Xiao, X. He, H. Li, H. Tong, and Y. Weng, “Operationally Feasible Synthetic Power-Grid Scenarios via Learning the AC-Operable Joint Distribution,” Aug. 04, 2026, arXiv: arXiv:2608.03878. doi: 10.48550/arXiv.2608.03878.

[19] Z. Yan and Y. Xu, “Real-Time Optimal Power Flow With Linguistic Stipulations: Integrating GPT-Agent and Deep Reinforcement Learning,” IEEE Trans. Power Syst., vol. 39, no. 2, pp. 4747–4750, Mar. 2024, doi: 10.1109/tpwrs.2023.3338961.

[20] Z. Zhou et al., “A Causal-Guided Multimodal Large Language Model for Generalized Power System Time-Series Data Analytics,” IEEE Transactions on Smart Grid, pp. 1–1, 2026, doi: 10.1109/TSG.2026.3714202.

[21] Y. Song, H. Yan, C. Sun, and J. Huang, “An LLM-Assisted Framework for Synthetic Power Network Graph Generation,” in 2024 IEEE 7th Student Conference on Electric Machines and Systems (SCEMS), Macao, Macao: IEEE, Nov. 2024, pp. 1–6. doi: 10.1109/SCEMS63294.2024.10756446.

[22] B. Ni et al., “An LLM-Driven Approach for Power Grid Structure Synthesis and Visualization,” Energy Conversion and Economics, vol. 7, no. 2, pp. 87–104, 2026, doi: 10.1049/enc2.70037.

[23] K. Deng, Y. Zhou, H. Zeng, Z. Wang, and Q. Guo, “Power Grid Model Generation Based on the Tool-augmented Large Language Model,” IEEE Trans. Power Syst., pp. 1–4, 2025, doi: 10.1109/TPWRS.2025.3609049.

[24] R. S. Bonadia, F. C. L. Trindade, W. Freitas, and B. Venkatesh, “On the Potential of ChatGPT to Generate Distribution Systems for Load Flow Studies Using OpenDSS,” IEEE Transactions on Power Systems, vol. 38, no. 6, pp. 5965–5968, Nov. 2023, doi: 10.1109/TPWRS.2023.3315543.

[25] K. Deng, Y. Zhou, Y. Yang, X. Yang, W. Dong, and Q. Guo, “Enhancing Power Grid Model Generation with Large Language Models via Progressive Fine-Tuning,” IEEE Trans. Power Syst., vol. 41, no. 6, pp. 4806–4817, Nov. 2026, doi: 10.1109/TPWRS.2026.3723876.

[26] S. Majumder et al., “Exploring the capabilities and limitations of large language models in the electric energy sector,” Joule, vol. 8, no. 6, pp. 1544–1549, Jun. 2024, doi: 10.1016/j.joule.2024.05.009.

[27] Z. Zhou, Y. Li, T. Xu, Y. Guo, Z. Yan, and M.-Y. Chow, “A Physics-guided Fine-tuned LLM-based Framework for Customized Power Distribution System Feeder Generation,” Jul. 08, 2026, arXiv: arXiv:2607.07237. doi: 10.48550/arXiv.2607.07237.